\documentclass[sigconf,screen]{acmart}

\usepackage{float}
\graphicspath{{images/}}
\usepackage{subcaption}
\usepackage[inline]{enumitem}
\usepackage{fancyvrb}
\usepackage{multirow}
\usepackage{tabularx}
\usepackage{listings}

\copyrightyear{2026}
\acmYear{2026}
\setcopyright{cc}
\setcctype{by-nc-nd}
\acmConference[CCS '26]{Proceedings of the 2026 ACM SIGSAC Conference on Computer and Communications Security}{November 15--19, 2026}{The Hague, Netherlands}
\acmBooktitle{Proceedings of the 2026 ACM SIGSAC Conference on Computer and Communications Security (CCS '26), November 15--19, 2026, The Hague, Netherlands}
\acmDOI{10.1145/3830454.3846690}
\acmISBN{979-8-4007-2871-6/2026/11}

\newcommand{\citeauthorNL}[1]{{\NoHyper\citeauthor{#1}\endNoHyper}}
\newcommand{\citeyearNL}[1]{{\NoHyper\citeyear{#1}\endNoHyper}}

\newcommand{\vantagepath}{images/vantage-}
\newcommand{\flowpath}{images/flow-}

\DeclareRobustCommand{\vantagenum}[1]{%
  \raisebox{-0.25\height}{\includegraphics[height=1.2em]{\vantagepath#1}}}
\newcommand{\vantagefig}[1]{\vantagenum{#1}}
\DeclareRobustCommand{\flownum}[1]{%
  \raisebox{-0.25\height}{\includegraphics[height=1.2em]{\flowpath#1}}}

\newcommand{\ccssep}{}
\newcommand{\ccstableitem}[1]{%
  \ccssep
  \citeauthorNL{#1}\ \citeyearNL{#1}~\cite{#1}%
  \renewcommand{\ccssep}{;\ }%
}
\newcommand{\ccstable}[1]{%
  (\begingroup
  \renewcommand{\ccssep}{}%
  \forcsvlist{\ccstableitem}{#1}%
  \endgroup)
}

\newcommand{\secref}[1]{\S\ref{#1}}
\newcommand{\appref}[1]{Appendix~\ref{#1}}
\newcommand{\strat}[1]{\textbf{S#1}}

\newcommand{\ratehigh}{\raisebox{-0.0ex}{\includegraphics[height=1.5ex]{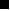}}}
\newcommand{\ratemed}{\raisebox{-0.0ex}{\includegraphics[height=1.5ex]{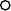}}}
\newcommand{\ratelow}{\raisebox{-0.0ex}{\includegraphics[height=1.5ex]{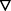}}}

\newcommand{\legendsquare}[1]{%
  \raisebox{-0.01ex}{\includegraphics{images/legend-#1.pdf}}}
\newcommand{\legenddottedrect}{%
  \raisebox{-0.01ex}{\includegraphics{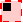}}}

\begin{document}

\date{}

\title{Coverage Illusion: Measuring Android TLS Instrumentation Gaps}

\author{Abhinav Saxena}
\affiliation{%
  \institution{University of Calgary}
  \department{Department of Computer Science}
  \city{Calgary}
  \state{Alberta}
  \country{Canada}}
\email{abhinav.saxena@ucalgary.ca}

\author{Joel Reardon}
\affiliation{%
  \institution{University of Calgary}
  \department{Department of Computer Science}
  \city{Calgary}
  \state{Alberta}
  \country{Canada}}
\email{joel.reardon@ucalgary.ca}

\begin{abstract}
TLS encryption provides the much-needed privacy and security for Internet traffic. 
It also, however, renders transmitted data opaque to users and researchers, preventing them from observing their own communication thus creating conditions in which privacy harms can occur undetected.
On desktop browsers and iOS, platform-enforced constraints centralize TLS handling within a single inspectable TLS stack, enabling tractable traffic analysis.
In contrast, Android permits apps to bundle arbitrary TLS libraries, making traffic instrumentation a persistent challenge. 
While previous research has established various TLS instrumentation techniques for collecting and analyzing both encrypted and unencrypted data flows, the comparative effectiveness and completeness of these approaches remains largely unevaluated.

We bridge this gap by critically examining three popular TLS instrumentation approaches in the literature and identifying their limitations. 
We further design and build Advaita, a novel eBPF-based TLS instrumentation framework that significantly outperforms existing approaches. 
Using Advaita, we uncover blind spots in existing approaches across popular apps known to circumvent analysis using generalized approaches, including TikTok, Instagram, and Snapchat, as well as apps that rely extensively on third-party components that exhibit non-overlapping behavioural signals.
Advaita detects at least 35\% more organizations receiving user traffic and 27\% more organizations receiving personally identifiable information than the next-best approach. 
We also document widespread violations of Google Play's mandatory developer policies by organizations including ByteDance, Meta, and Google, 35 of which were detected exclusively by our approach and appear to violate platform rules for app removal.
Our findings underscore that privacy audits relying on existing approaches underestimate the scope of data collection patterns on Android and produce an incomplete picture, with direct implications for policy enforcement.

\end{abstract}



\maketitle

\section{Introduction}

Mobile applications use Transport Layer Security (TLS) to encrypt network communications, ensuring confidentiality and integrity between clients and servers. While encryption provides much-needed privacy for data in transit, it can also be a double-edged sword, as encrypted network channels enable covert data collection by third-party components, also known as Software Development Kits (SDKs), without explicit user consent. TLS instrumentation frameworks allow users to decrypt this traffic and see what data was actually transmitted.

The effectiveness of these frameworks, however, varies depending on the TLS stack an app uses, the SDKs that incorporate TLS, the underlying TLS libraries, Android OS system components involved, the transport protocols, and the vantage points from which these frameworks operate. Our study aims to measure the scope and fidelity of popular TLS instrumentation techniques across a corpus of mobile applications, in the interest of privacy, transparency, and the right to audit digital systems. 
Our key contributions are summarized as follows:

\begin{enumerate}
  \sloppy
  \item \textbf{Android TLS Stack Fragmentation:} We first provide a systematic characterization of Android TLS stack fragmentation across different architectural layers and show its impact on instrumentation coverage. Compounding this, unlike other platforms, TLS key extraction via \texttt{SSLKEYLOGFILE} on production Android devices is not only obscure but also effectively unavailable, leaving users unable to inspect their own encrypted traffic independently.
  \item \textbf{TLS Instrumentation Analysis:} We analyze and discuss how various TLS instrumentation techniques are implemented across distinct vantage points and their limitations. Building on this systematic analysis, we developed an eBPF-based TLS instrumentation framework, \textbf{Advaita},\footnote{In the philosophy of Advaita Vedanta, the question of free will is nuanced because it depends entirely on the `vantage point' from which you view reality.} that addresses the fundamental limitations of existing techniques.
  \item \textbf{Coverage Analysis:} We evaluate four TLS instrumentation techniques using HTTP request counts and Personally Identifiable Information (PII) transmissions as complementary coverage metrics. Statistical analysis across 50 apps and 460 data recipients shows that Advaita decrypts 91\% of TLS sessions on average and outperforms existing techniques regardless of HTTP protocol version and PII type.
  
  \item \textbf{Observability Gap Assessment:} We measure the gaps across instrumentation techniques, including the proportion of unobservable traffic caused by certificate pinning and custom native TLS libraries. We show that unobserved traffic arises from an interplay of multiple factors, and characterizing these gaps based on binary metrics, such as whether pinning occurred, is insufficient. Instead, a more meaningful measure is how much of an app's or SDK's behaviour was actually observed.
  
  \item \textbf{Privacy Policy Compliance Analysis:} 
We present case studies illustrating how incomplete TLS instrumentation can lead to misleading conclusions about real-world data collection by mobile apps. While at least 32\% of all PII recipients co-transmit data in ways that may violate Google Play Policy, existing approaches systematically undercount these violations.
\end{enumerate}

\noindent 
Finally, in the interest of data transparency and to support the research
community in advancing work in this area, we have made our dataset publicly
available.  To the best of our knowledge, we provide the first publicly
available dataset~\cite{advaita-artifact} of decrypted TLS traffic from widely
used applications, including TikTok, Snapchat, Instagram, Facebook, and CapCut on
Android. 
We hope that our study informs policymakers, technology developers, and users alike, ultimately contributing to the development of more user-centric data security practices that honour user data's security and sovereignty.

  \section{Background}\label{sec:background}
For over a decade, researchers have been working on recovering visibility into encrypted app traffic. 
While unencrypted traffic can be captured and audited at the network layer, the encrypted traffic payload remains opaque without decryption, providing limited insights. Therefore, comprehensive traffic analysis requires decrypting connections, which in turn requires instrumentation of the TLS stack.
Previous work on TLS traffic decryption can be summarized into one of three broad strategies:
\begin{enumerate}[label=\textbf{S\arabic*:}]
    \item \textbf{TLS Key Extraction:} by capturing TLS session keys while performing simultaneous packet capture, and using those keys to decrypt the traffic offline.
    \item \textbf{MITM Interception:} by performing an
 active man-in-the-middle attack by terminating and
 re-establishing TLS sessions, presenting its own
 certificate to the client using tools such as Mitmproxy~\cite{MitmproxyInteractiveHTTPS}.
    \item \textbf{API-level Interception:} by instrumenting TLS APIs, logging plaintext writes before encryption, and plaintext reads after decryption, using tools such as Frida~\cite{FridaWorldclassDynamicb}.
\end{enumerate}

\noindent Applying either strategy to desktop platforms or even Apple's iOS is tractable because there is a single, unified TLS stack~\cite{incAppReviewGuidelines, ThirdpartySDKRequirements}. 
On Android, however, no such uniformity exists. 
While Android does provide a default TLS implementation, \emph{Conscrypt}~\cite{Conscrypt}, which uses the BoringSSL TLS library~\cite{BoringsslIncludeOpenssl}, apps are free to bundle their own TLS implementations as native libraries or rely on third-party SDKs that do so on their behalf. 
TLS instrumentation tools for Android exist, but they fall short due to coverage gaps introduced by the absence of a unified TLS stack. 
Consequently, TLS-encrypted traffic on Android traverses multiple \emph{fragmented} architectural layers, each of which introduces potential blind spots and coverage gaps for TLS instrumentation.

\paragraph{Android TLS Fragmentation}\label{sec:fragmentation}
At the \emph{application layer}, coverage gaps can occur when the app chooses to invoke different APIs, which in turn determine different TLS paths. For example, using either OkHttp, Cronet, WebView~\cite{WebViewDocsGoc}, or the default Java APIs results in different TLS entry points. 
At the \emph{TLS library layer}, gaps arise depending on how encryption or decryption occurs. For example, QUIC and TLS 1.3 use different cryptographic primitives than TLS 1.2 and DTLS\@. 
Similarly, BoringSSL's encryption APIs somewhat differ from Meta's Fizz TLS library. At the \emph{Android system layer}, components outside the application sandbox perform their own TLS operations. 
These include modules such as the DNS resolver 
and the tethering module, each with its own isolated BoringSSL, as well as Android's WebView implementation, System WebView, which ships its own Chromium-bundled BoringSSL instance independent of Conscrypt. Vendor-specific Android builds such as Samsung One UI and Xiaomi MIUI may further modify system components, alter library paths, or introduce additional isolated TLS-capable services or implementations.
At the \emph{kernel layer}, fragmentation-associated coverage gaps exist around kernel-managed socket operations because instrumentation tools may not support IPv4 and IPv6 sockets equally. 
Finally, at the \emph{network layer}, while passive packet capture using tools such as \texttt{tcpdump} is possible, and is sufficient for auditing unencrypted traffic, it is ineffective against encrypted traffic.
Proxy-based approaches can decrypt traffic but require it to be routed through the proxy, which presents its own challenges, such as certificate pinning. 

\paragraph{TLS Key Extraction on Android}\label{subsec:key_extraction}
Among the three strategies (\strat{1}, \strat{2}, and \strat{3}), TLS key extraction is ideal for evidence gathering and reproducible analysis, as 
\begin{enumerate*}[label= (\roman*), itemjoin={{, }}, itemjoin*={{, and }}]
\item it does not modify TLS sessions
\item it preserves traffic in standard pcap format
\item it produces a faithful record of on-wire behaviour, including transport-layer metadata.
\end{enumerate*}
For this reason, TLS libraries typically provide mechanisms specifically for TLS key extraction by supporting TLS key logging in \texttt{SSLKEYLOGFILE} format~\cite{ietf-tls-keylogfile-05}.
However, Android's TLS implementations gate key logging behind build flags that require modifying read-only system components. 
Conscrypt requires recompiling the library to enable compile-time static variables that log keys to Logcat~\cite{ConscryptCommonSrc}. 
System WebView supports TLS key extraction via command-line switches, but only on non-production builds~\cite{CommandLineUtiljavaChromiumCode}. 
On desktop platforms, Chromium-based browsers expose key logging via the \texttt{SSLKEYLOGFILE} environment variable. 
On Android, however, this facility is absent from production builds.
At the BoringSSL layer, key collection is possible through a callback function~\cite{ConscryptCommonSrca}. 
However, System WebView removes or inlines this
facility in production builds, and Conscrypt does
not expose it without modifications to the runtime
environment. Even with these modifications, TLS key
extraction remains non-trivial due to two limitations
in BoringSSL's design, which we discuss along with
our solutions in \appref{sec:challenges}.

\begin{table}[!tbp]
\caption{PII types observed across vantage points, classified by
identifier scope and resettability following Google's identifier
best-practices taxonomy~\cite{BestPracticesUnique}.}\label{tab:pii_taxonomy}
\centering
\small
\begin{tabularx}{\columnwidth}{lXcc}
\toprule
\textbf{Category} & \textbf{PII Type} & \textbf{Scope} & \textbf{Reset.} \\
\midrule
\multirow{5}{*}{Device}
  & Advertising ID (GAID) & D & UR \\
  & Android ID (SSAID)    & G$^a$ & FR \\
  & GSF ID                & D & FP$^b$ \\
  & Device Serial         & D & FP \\
  & Device IMEI           & D & FP \\
\midrule
\multirow{3}{*}{Installation}
  & App Set ID              & G$^c$ & IR$^d$ \\
  & Firebase Installation ID & S    & IR \\
  & Firebase App Instance ID & S    & IR \\
\midrule
\multirow{5}{*}{Account}
  & Google Account Name     & D & AT$^e$ \\
  & Google Account Email    & D & AT$^e$ \\
  & Gmail Profile Picture   & D & AT$^e$ \\
  & Contact Phone / Email / Address & D & AT$^e$ \\
  & Photos Copyright        & S & AT$^e$ \\
\midrule
\multirow{4}{*}{Location}
  & Location.        & S & E \\
  & Router Location  & S & E \\
  & Video Location   & S & E \\
  & Photos Location  & S & E \\
\midrule
\multicolumn{4}{l}{\scriptsize\textit{Scope:} D=Device, G=App group, S=Single app} \\
\multicolumn{4}{l}{\scriptsize\textit{Reset.:} FP=FDR-persistent (survives factory reset; hardware-bound),} \\
\multicolumn{4}{l}{\scriptsize\phantom{\textit{Reset.:} } FR=FDR-reset (reset on factory reset), IR=Install-reset, UR=User-resettable} \\
\multicolumn{4}{l}{\scriptsize\phantom{\textit{Reset.:} } AT=Account-tied, E=Ephemeral} \\
\bottomrule
\end{tabularx}
\par\vspace{1.5pt}
\raggedright
\scriptsize
$^a$Scoped per signing key since Android~8.0; no longer classified as a persistent device identifier per Google Play policy (April~2025)~\cite{PolicyAnnouncementApril}.\\
$^b$Regenerated on factory reset but re-associated upon Google account sign-in\\
$^c$Shared across apps from the same developer.\\
$^d$Also resets after 13 months of inactivity.\\
$^e$Persistence tied to Google account, not device hardware.\\
\end{table}

\paragraph{Android Components \& Terminology} 
We now describe the Android system components and Android terminology relevant to TLS instrumentation. 
A \emph{hook} redirects a target function's execution to custom code by overwriting its first instructions with a jump to a handler. 
An \emph{agent library} is a shared library injected into a target process to install hooks within that process's address space. 
The \emph{zygote} is a process factory that preloads all common Java classes and resources and maps shared native libraries into memory. When a user launches an application, the zygote is forked into a child process that inherits all preloaded memory.
\ \emph{Injection} loads an agent library into a process, either via \texttt{ptrace} or by loading it into the zygote so that all subsequently forked apps inherit it. 
The latter, known as \emph{zygote injection}, can entail patching the zygote ELF binary to load a custom library.
Modern apps encrypt connections using TLS 1.2, TLS 1.3, QUIC, and DTLS, all of which share underlying key derivation mechanisms; we use the term \emph{TLS} throughout to refer to them collectively.

\paragraph{Linux eBPF on Android}
Android's Linux kernel supports eBPF, a subsystem that allows user-defined programs to execute in kernel context. A \emph{uprobe} attaches to a function entry point in a userspace library and captures its arguments; a \emph{uretprobe} attaches to the same function's return and captures its return value. Together, they enable userspace passive observation of any function in any mapped library without modifying the library or the application. Similarly, \emph{kprobe} and \emph{kretprobe} provide the same capability for kernel functions, enabling visibility into TCP and UDP socket operations. Moreover, with the Generic Kernel Image (GKI), Android ensures that all devices share the same common kernel~\cite{AndroidCommonKernels}, providing consistent eBPF support across devices.

\paragraph{Privacy Policy Framework}
Android exposes a range of identifiers and personal data that apps may transmit to remote servers. Furthermore, we identified 19 distinct PII types and show them in Table~\ref{tab:pii_taxonomy}. Using Google's identifier best-practices taxonomy~\cite{BestPracticesUnique}, which classifies identifiers by \emph{scope} and \emph{resettability}. Drawing parallels from iOS, where Apple enforces privacy policies through App Store review and app removal, we consider Google Play Ads~\cite{AdsPlayConsole} and User Data policies~\cite{UserDataPlay} to be analogous.  
We use this taxonomy throughout to classify detected PII transmissions and assess the policy relevance of co-transmission patterns.
We use \emph{data recipient} (DR) to refer to the organization that operates the network destination to which PII is transmitted, consistent with GDPR \citep[Art.~4(9)]{gdpr}. This is an organizational classification based on domain ownership; we use the terms data recipients, organizations, company, and entity interchangeably.

\begin{figure*}[htbp]
    \centering
    \includegraphics[width=\textwidth]{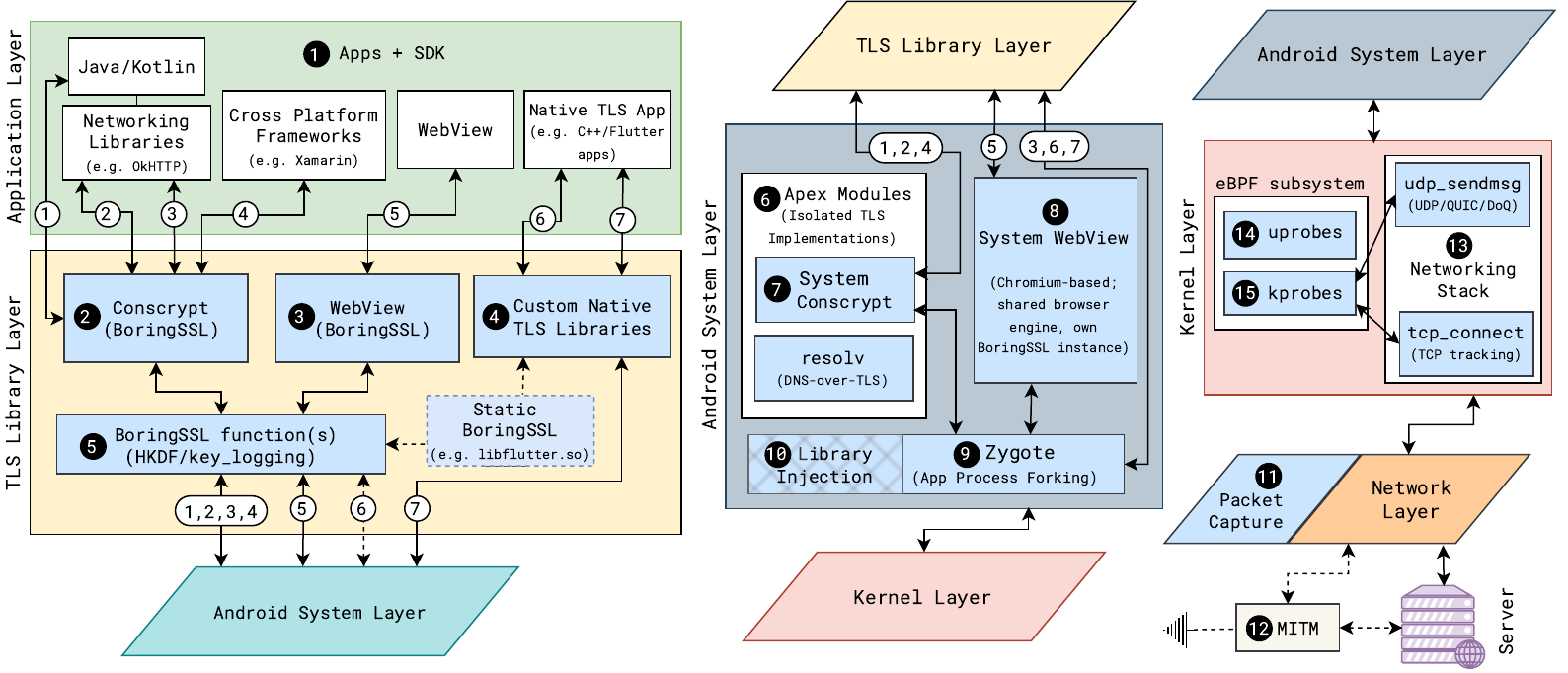}
    \caption{TLS Instrumentation Vantage Points}{\parbox{\textwidth}{
    \small
    TLS instrumentation on Android is inherently challenging due to fragmentation across multiple layers. At the application and TLS layers, apps and SDKs may implement TLS through any of seven possible flows (marked~\flownum{1}--\flownum{7}), using Java APIs, cross-platform frameworks, WebView, or native code with bundled TLS libraries. Further fragmentation occurs at the system layer, where isolated TLS implementations differ depending on whether the app uses the system WebView, Conscrypt, or a bundled library; at the kernel level, across combinations of IPv4/IPv6 and TLS/QUIC\@; and at the network layer, depending on whether a proxy is used. The variability in app or SDK behaviour and gaps in TLS instrumentation techniques often reflect fragmentation within the Android ecosystem rather than a deliberate choice. We identify 15 distinct vantage points (marked~\vantagenum{1}--\vantagenum{15}) across the five layers. 
    }
    }\label{fig:arch}
    \Description{Figure shows different TLS instrumentation vantage points on Android and fragmentation in Android ecosystem. Full details provided in caption/text.}
\end{figure*}

\section{TLS Vantage Point Analysis}\label{sec:vantages}
In this section, we identify 15 distinct vantage points used by prevalent TLS instrumentation approaches and trace the journey of a byte from its origin to its destination server to map the coverage gaps across the five architectural layers (\secref{sec:fragmentation}). We use this discussion to demonstrate that fragmentation manifests not only across TLS architectural layers but also within them. 
We start at the application layer, where a byte's journey begins when a user opens an application that connects to a server (say \texttt{example.com}). The byte
originating from a network request from an app or SDK (Figure~\ref{fig:arch};~\vantagefig{1}) may take
one of seven distinct code paths, which we refer to as \emph{flows}. The seven flows are as follows:
\begin{enumerate}
    \item Flow~\flownum{1}: using the default Android system TLS implementation through standard Java APIs (\texttt{javax.net.ssl}), which on Android are using by Conscrypt and BoringSSL (\vantagenum{2})\@.
    \item Flow~\flownum{2}: using networking libraries such as \texttt{OkHttp}~\cite{OverviewOkHttp} that delegate TLS to the registered Java security provider. While \texttt{OkHttp} can be configured to use different TLS implementations, on Android it defaults to Conscrypt (\vantagenum{2}). %
    \item Flow~\flownum{3}: using networking libraries that bundle their own Conscrypt (\vantagenum{2}) implementations.
    \item Flow~\flownum{4}: using custom cross platform frameworks such as Xamarin~\cite{dotnet-botAndroidMessageHandlerClassXamarinAndroidNet} and React Native~\cite{ReactNativeLearn}, that may internally invokes platform's Conscypt (\vantagenum{2}) APIs for TLS\@.
    \item Flow~\flownum{5}: using Android WebViews~\cite{WebViewDocsGoa} (\vantagenum{3}), a content embedder that uses Chromium~\cite{WebViewDocsGoc} under the hood, which uses BoringSSL for its TLS implementation~\cite{BoringSSL}.
    \item Flow~\flownum{6}: using platform-specific native code; apps or SDK may choose to bundle their own BoringSSL as a shared library, and use it directly in native code, or connect it through Java Native Interface (JNI) to implement TLS functionality. Frameworks such as Flutter~\cite{FlutterBuildApps} statically link BoringSSL (\vantagenum{4}) into their runtime binary.
    \item Flow~\flownum{7}: using third-party TLS libraries; apps or SDKs may consider using a separate, independent third-party TLS library (\vantagenum{4}), such as OpenSSL~\cite{OpenSSL2025}, Fizz by Meta~\cite{FacebookincubatorFizz847fbe525fcf010a7937128a4c344f8824ebe564} or wolfSSL~\cite{WolfSSLEmbeddedSSL}.
\end{enumerate}

\noindent So far, we have established that of the seven possible TLS-related flows on Android, four rely on the Conscrypt-based TLS libraries (\vantagenum{2}) and six on an underlying BoringSSL implementation. Since BoringSSL provides the necessary core cryptographic operations to implement the TLS protocol in these flows, an implied universal vantage point (\vantagenum{5}) for capturing TLS keys is using either the Hash Key Derivation Functions (HKDFs), where the keys are generated, or specific key-logging support (\secref{subsec:key_extraction}).

The byte reaches the Android System Layer after traversing the application and
TLS layers, where it encounters the Android platform's components and libraries.
While both the application and TLS library layers operate within the application
sandbox, the Android system layer consists of components that exist outside the
app sandbox, are shared by all apps, and require system-level access to be
instrumented.
Among the system layer
components include System Conscrypt (\vantagenum{7}), which handles
TLS traffic for Flows~\flownum{1},~\flownum{2}, and~\flownum{4} for
all apps, and System WebView (\vantagenum{8}) which handles WebView
traffic flows (Flow~\flownum{5}) for all apps. Further, System
Conscrypt and \texttt{resolv}, among other components, are distributed as APEX modules (\vantagenum{6}),
	each with its own isolated TLS implementation, deepening the
	fragmentation at this layer. Finally, at this layer, all flows
	(Flows~\flownum{1}--\flownum{7}) reach the Zygote process. 
A vantage point into the Zygote process (\vantagenum{10}) is automatically inherited by all app processes, providing system-wide coverage. Hooking into a specific app process using \texttt{ptrace}, on the other hand, provides app-scoped visibility rather than system-wide (\vantagenum{9}).

Subsequently, the byte reaches the kernel layer after the Android System layer, where it encounters the networking stack (\vantagenum{13}) and the eBPF subsystem. Fragmentation at this layer is based on transport protocols and kernel compatibility; for example, TCP and IPv4 socket-associated vantage points differ from those of UDP and IPv6, and the device kernel may not support tracepoints for either. Regardless, all connections are routed through kernel networking functions, which can be inspected with kprobes (\vantagenum{14}). Complementing kprobes, uprobes (\vantagenum{15}) provide a kernel-based hooking facility for user-space functions, enabling visibility into TLS operations without modifying the target process.

Finally, at the network boundary, instrumentation can occur on-device or off-device. On-device capture (\vantagefig{11}) passively records network traffic using tools such as \texttt{tcpdump}. Off-device capture uses a MITM proxy (\vantagefig{12}) that terminates and re-establishes TLS connections, decrypting and re-encrypting traffic as an intermediary between client and server.

Through this discussion, we find that instrumentation at the vantage point \vantagenum{5} to capture keys using HKDFs or specialized key-logging functions would cover six of the seven possible flows. However, neither is available to users in practice, as discussed in \secref{sec:background}.

\section{TLS Instrumentation Approaches}\label{sec:related}

Various techniques exist to decrypt TLS connections; each has advantages and disadvantages, reflecting both Android's fragmented TLS architecture and the trade-offs intrinsic to the vantage points at which they operate. To evaluate existing approaches, we develop a six-point evaluation framework based on the challenges posed by the current privacy landscape to the privacy research community. We identify gaps in the current TLS instrumentation state of the art based on the following parameters:
\begin{enumerate}
\item \textbf{Protocol Coverage (CR1)}: Does the technique support all TLS versions (including QUIC)? An ideal solution should provide visibility and decrypt all flows, regardless of protocol. 
\item \textbf{Non-Intrusive (CR2)}: Does the technique require any modification of the target application and allow capturing traffic passively? The observed behaviour should reflect what would naturally occur on a user's device without instrumentation, and hence be non-intrusive, with neither performance implications nor app behavioural differences.
\item \textbf{Portability (CR3)}: Does the technique work across different devices and can run on different makes of production devices? It should be portable, as end-user fragmentation reduces observability and device manufacturers can modify TLS stacks and networking frameworks, thereby affecting traffic coverage. 
\item \textbf{Safe (CR4)}: Does the technique offer a low risk for production environments? Techniques requiring root or trust-store modifications may expose the device to specific attack vectors and thus may not be deployable at scale on stock devices.
\item \textbf{Detection Evasion (CR5)}: Does the instrumentation technique enable evasion of detection mechanisms implemented by applications? Ideally, it should be resistant to anti-analysis mechanisms since apps or SDKs might change behaviour if they detect instrumentation.
\item \textbf{Scalability (CR6)}: Does the instrumentation technique capture flows from multiple apps on the device simultaneously? For users to monitor and measure app interactions on the device, the technique should support simultaneous monitoring of multiple applications.
\end{enumerate}

\noindent An ideal TLS instrumentation approach satisfies all six criteria (\textbf{CR1--CR6:}~$\ratehigh$). We survey seven existing techniques, identify their shortcomings, and summarize our findings in Table~\ref{tab:comparison}. In \secref{sec:advaita} we introduce Advaita, our novel eBPF-based framework for in-kernel userspace probing, and show it addresses the limitations of existing approaches.

\subsection{App Code Modification}\label{subsec:appcodemod}
One approach to TLS instrumentation is to rewrite app or SDK code (Fig.~\ref{fig:arch}; \vantagefig{1}) by decompiling APKs, injecting monitoring code, and repackaging the application. This can instrument any TLS version, including QUIC with custom implementations (\textbf{CR1 Protocol Coverage:}~$\ratehigh$ High), but the required code changes make it inherently invasive (\textbf{CR2 Non-Intrusive:}~$\ratelow$ Low). Compatibility across Android versions depends on the target architecture (\textbf{CR3 Portability:}~$\ratehigh$ High), and safety risks are minimal since changes are confined to the target application (\textbf{CR4 Safe:}~$\ratehigh$ High). However, modified applications can trigger integrity checks, making detection likely (\textbf{CR5 Detection Evasion:}~$\ratelow$~Low), and changes must be applied per-app, limiting scalability (\textbf{CR6 Scalability:}~$\ratelow$~Low). Aurasium~\cite{xu2012aurasium} demonstrates this repackaging approach for privacy monitoring, injecting code to intercept API calls to sensitive identifiers such as IMEI, though it does not specifically target TLS-encrypted traffic.

\subsection{Source Code Instrumentation (SCI)}

At the system layer, TLS traffic instrumentation can be done with modification of AOSP source code, as done by Taintdroid~\cite{enckTaintDroidInformationFlowTracking2014}, TaintART~\cite{TaintARTProceedings2016}, and~\citeauthorNL{reardon50WaysLeak2019}~\cite{reardon50WaysLeak2019}.
SCI is non-intrusive, requires no app modification, and imposes low performance overhead (\textbf{CR2:}~$\ratehigh$). It monitors all system and app interactions without being tied to a specific app (\textbf{CR6:}~$\ratehigh$). However, AOSP code modifications are complex to maintain, device-specific, and often incompatible across Android versions and device manufacturers (\textbf{CR3:}~$\ratelow$), and system-wide changes risk stability (\textbf{CR4:}~$\ratelow$). Moreover, SCI only instruments the Android framework's TLS stack and lacks visibility into apps that bundle native TLS libraries (\textbf{CR1:}~$\ratemed$). Finally, while custom AOSP builds can be detected when running on emulators~\cite{AndroidEmulatorDetection2025}, they ship with a non-production key by default, which makes them prone to detection (\textbf{CR5:}~$\ratemed$). In particular,~\citeauthor{reardon50WaysLeak2019} enforce Conscrypt as the sole Java-level TLS provider, instrument post-decryption socket reads and pre-encryption writes (\vantagefig{7}), and replace the System WebView with a custom-modified version (\vantagefig{8}); we refer to their instrumentation approach as Aosp-Sci throughout this paper, since we use their method as a comparator for our evaluation.

\begin{table*}[!tbp]
  \caption{Android TLS Instrumentation Techniques Comparison}\label{tab:comparison}
  \centering
  \small
  \begin{tabularx}{\textwidth}{@{}>{\raggedright\arraybackslash}p{3cm}*{6}{c}X@{}}
  \toprule
    & \multicolumn{6}{c}{\textbf{Evaluation Criteria}} & \\
    \cmidrule(lr){2-7}
    \textbf{Instrumentation Method} &
    \rotatebox{90}{\parbox{2.2cm}{\raggedright Protocol\\Coverage}} & 
    \rotatebox{90}{\parbox{2.2cm}{\raggedright Non-Intrusive\\Operation}} & 
    \rotatebox{90}{\parbox{2.2cm}{\raggedright Portability}} & 
    \rotatebox{90}{\parbox{2.2cm}{\raggedright Safety}} & 
    \rotatebox{90}{\parbox{2.2cm}{\raggedright Evasion\\Resistance}} & 
    \rotatebox{90}{\parbox{2.2cm}{\raggedright Scalability}} & 
    \textbf{Representative Work} \\
    \midrule
    App Modification 
      & \(\ratehigh\)  & \(\ratelow\) & \(\ratehigh\)  & \(\ratehigh\)  & \(\ratelow\) & \(\ratelow\) 
      &Aurasium~\ccstable{xu2012aurasium} \\
    \midrule
    Source Code Instrumentation (SCI)
      & \(\ratemed\)         & \(\ratehigh\)  & \(\ratelow\) & \(\ratelow\) & \(\ratemed\)         & \(\ratehigh\)  
      & Aosp-Sci\textsuperscript{\dag}~\ccstable{reardon50WaysLeak2019}; TaintART~\ccstable{TaintARTProceedings2016}; 
      ARTDroid~\ccstable{costamagna2016artdroid}; 
      TaintDroid~\ccstable{enckTaintDroidInformationFlowTracking2014}\\
    \midrule
    Man-In-The-Middle Proxy (MITM)
      & \(\ratemed\)    
      & \(\ratelow\)
      & \(\ratehigh\) 
      & \(\ratehigh\)
      & \(\ratelow\)        
      & \(\ratehigh\)
      & Mitmproxy\textsuperscript{\dag}~\ccstable{pourali2024racing,heidHaventWeMet2024,pradeep2022comparative,nguyenShareFirstAsk,tangariAnalyzingSecurityIssues2021}; Lumen\textsuperscript{\dag}~\ccstable{razaghpanah2017studying} \\
    \midrule
    Kernel Module 
      & \(\ratelow\) & \(\ratehigh\)  & \(\ratelow\) & \(\ratelow\) & \(\ratehigh\)  & \(\ratehigh\)  
      & DaVinci~\ccstable{davinci}, MADAM~\ccstable{diniMADAMMultilevelAnomaly2012}\\
    \midrule
    Virtual Machine Introspection (VMI)    
      & \(\ratemed\)         & \(\ratehigh\)  & \(\ratelow\) & \(\ratehigh\)  & \(\ratehigh\)  & \(\ratehigh\) 
    & TLSkex\textsuperscript{\dag}~\ccstable{taubmannTLSkexHarnessingVirtual2016}; PANDA~\ccstable{dolan-gavittRepeatableReverseEngineering2015}; DroidScope~\ccstable{yanDroidScopeSeamlesslyReconstructing};  \\
    \midrule
    Userspace Library Injection
      & \(\ratemed\)         
      & \(\ratemed\)  
      & \(\ratehigh\)  
      & \(\ratelow\) 
      & \(\ratemed\)         
      & \(\ratemed\) 
      & Frida\textsuperscript{\dag}~\ccstable{wessels2025hytrack, kochImpactDefaultMobile2025,arkalakisAbandonAllHope,pourali2024racing,pradeep2022comparative}; TraceDroid~\textsuperscript{\dag}\ccstable{cuiTraceDroidRobustNetwork2022}  \\
    \midrule
    In-Kernel Userspace Probing
      & \(\ratehigh\)         
      & \(\ratehigh\)  
      & \(\ratehigh\)  
      & \(\ratehigh\) 
      & \(\ratehigh\)         
      & \(\ratehigh\)  
      & \textbf{Advaita\textsuperscript{\dag} (this work)} \\
    \bottomrule
\end{tabularx}
  \raggedright\footnotesize
  \(\ratehigh\)~High \quad \(\ratemed\)~Medium \quad \(\ratelow\)~Low \quad
  \textsuperscript{\dag}~TLS-specific instrumentation \quad
\end{table*}

\subsection{Userspace Library Injection}\label{subsec:injection}
Userspace library injection techniques such as Xposed~\cite{LSPosedLSPosed2025, qiuAppTraceDynamicTrace2015}, Frida~\cite{FridaWorldclassDynamicb, cuiTraceDroidRobustNetwork2022}, and ARTDroid~\cite{costamagna2016artdroid} hook into target processes, intercepting calls to specific functions by injecting custom code at the userspace level. 
Xposed and its successor, LSPosed, operate by modifying the Zygote process (\vantagefig{10}), ensuring that all subsequent application processes inherit hooks, while Frida uses
{\ttfamily ptrace} to attach to individual target processes (\vantagefig{9}) and inject its agent
into the process address space. Nonetheless, handling differences in data structures across compiler settings and TLS library versions introduces notable coverage limitations~\cite{taubmann2018droidkex} (\textbf{CR1:}~$\ratemed$). These tools do not modify app source code but incur performance overhead (\textbf{CR2:}~$\ratemed$) and require elevated privileges, raising safety concerns (\textbf{CR4:}~$\ratelow$). Frida supports multiple Android versions and vendors (\textbf{CR3:}~$\ratehigh$), though many apps and SDKs can detect library injection~\cite{MuellerberndtFridadetectionCouple} (\textbf{CR5:}~$\ratemed$). 
Finally, since tools like Frida hook a single process, capturing flows across multiple apps is challenging (\textbf{CR6:}~$\ratemed$)

\subsection{Man-in-the-Middle (MITM)}
A MITM proxy (\vantagefig{12}) performs a MITM attack by presenting itself as a server and tricking the client into accepting a fake certificate. It impersonates the server by providing the client with a server certificate signed with its own key, allowing it to intercept and decrypt communications. MITM can be achieved using an off-device TLS proxy, such as Mitmproxy~\cite{MitmproxyInteractiveHTTPS} or Charles Proxy~\cite{CharlesWebDebugging}, or an on-device proxy, such as Lumen Privacy Monitor proposed by~\citeauthorNL{razaghpanah2018apps}~\cite{razaghpanah2018apps}.

For MITM, while the protocol support for Android TLS instrumentation may vary depending on the proxy tool, proxies struggle with QUIC implementations~\cite{QUICHTTP3} (\textbf{CR1:}~$\ratemed$). Further, MITM proxies can work across any Android device with configurable networking, do not require app modification, and are considered portable (\textbf{CR3:}~$\ratehigh$). Proxies can monitor multiple applications simultaneously (\textbf{CR6:}~$\ratehigh$) with minimal system impact (\textbf{CR4:}~$\ratehigh$). However, active traffic interception makes MITM an intrusive approach (\textbf{CR2:}~$\ratelow$). They also require installing a custom CA in the device's root store, which can be detected through certificate validation, and certificate pinning in Android apps can detect proxy interception (\textbf{CR5:}~$\ratelow$). 

\subsection{Hybrid Approaches}
A hybrid approach combines multiple instrumentation techniques. ARTDroid~\cite{costamagna2016artdroid} uses userspace library injection with SCI, while several recent studies combine Frida or Frida-based tools such as Objection~\cite{SensepostObjection2026} for certificate pinning bypass with Mitmproxy for traffic capture~\cite{pourali2024racing, nguyenShareFirstAsk, heidHaventWeMet2024, wessels2025hytrack, kochImpactDefaultMobile2025, arkalakisAbandonAllHope}. Notably,~\citeauthorNL{pradeep2022comparative}~\cite{pradeep2022comparative} used this combination to investigate over 2,564 Android apps, finding that 0.9--8\% employed certificate pinning at runtime, predominantly in the finance category. Among the apps using custom TLS implementations, 51.51\% could be circumvented using Frida, though disabling pinning did not yield a statistically significant increase in observed PII\@.

\subsection{Kernel Modules}
A custom kernel module can trace system calls and internal kernel functions without modifying the Linux kernel, enabling interception of cryptographic operations and network connections by hooking into the networking stack (\vantagefig{13}).~\citeauthorNL{davinci} proposed Davinci~\cite{davinci}, a kernel module for hooking into system calls for dynamic analysis. Kernel-level monitoring operates without modifying applications (\textbf{CR2:}~$\ratehigh$), is difficult for applications to detect (\textbf{CR5:}~$\ratehigh$), and provides system-wide visibility (\textbf{CR6:}~$\ratehigh$). However, kernel signing requirements and breakage across kernel release cycles limit portability on production Android devices (\textbf{CR3:}~$\ratelow$). The module cannot access application-level TLS implementations, native library functions, or Android framework APIs (\textbf{CR1:}~$\ratelow$), and a single bug at this privilege level could crash the device (\textbf{CR4:}~$\ratelow$).

\subsection{Virtual Machine Introspection (VMI)}\label{subsec:vmi}
Finally, various attempts have been made to capture ephemeral secrets for TLS sessions using Virtual Machine Introspection (VMI) by monitoring Android TLS traffic and memory from outside the virtual machine. 
Tools such as DroidScope~\cite{yanDroidScopeSeamlesslyReconstructing} and PANDA~\cite{dolan-gavittRepeatableReverseEngineering2015} are non-intrusive (\textbf{CR2:}~$\ratehigh$), nearly impossible for applications to detect (\textbf{CR5:}~$\ratehigh$), capable of monitoring multiple apps simultaneously (\textbf{CR6:}~$\ratehigh$), and safe since no modifications to the monitored system are required (\textbf{CR4:}~$\ratehigh$). However, they primarily run in emulated environments rather than on physical devices, limiting portability (\textbf{CR3:}~$\ratelow$).\ \citeauthorNL{taubmannTLSkexHarnessingVirtual2016}~\cite{taubmannTLSkexHarnessingVirtual2016} extended this approach with TLSkex, which extracted master keys from virtual machine memory snapshots to decrypt TLS sessions. However, it only supported TLS 1.2 with no support for TLS 1.3 or QUIC (\textbf{CR1:}~$\ratemed$).

\subsection{Advaita: In-Kernel Userspace Probing}\label{sec:advaita}
In \secref{subsec:appcodemod}--\secref{subsec:vmi}, we discussed different ways to perform TLS instrumentation on Android, which we summarize in Table~\ref{tab:comparison}. Because none of the existing approaches satisfy the six-point criteria outlined at the start of this section, we develop our own TLS instrumentation framework, Advaita, that uses eBPF uprobes (\vantagefig{14}) and uretprobes to extract TLS secrets from native libraries. 

Advaita defines eight eBPF userspace probes, each focused on a specific
function or feature in TLS libraries. The eight probes provide us with four
pairs of uprobes and uretprobes, which hook into: HKDF functions for logging TLS 1.3 and QUIC secrets, PRF~\cite{BoringsslCryptoFipsmodule} for logging TLS 1.2 and DTLS related secrets, and key-logging~\cite{BoringsslSslTls13_enccca} facilities (\vantagefig{5}) to extract the TLS session keys.  Advaita also hooks into the networking stack (\vantagefig{13}) using kprobes to track TCP and QUIC connections, while capturing encrypted traffic using \texttt{tcpdump} (\vantagefig{11}). Since running eBPF programs requires Linux capabilities restricted on stock Android devices, we build our own GKI common kernel~\cite{KernelCommonGit} that is modified to provide these capabilities at runtime to the Advaita userspace program. Additionally, we built our own custom version of System WebView (\vantagefig{8}) and replaced it with one that can extract TLS keys on production devices.
Finally, Advaita performs Zygote injection (\vantagefig{10}) to re-export specific inlined functions for hooking. We discuss various implementation-related challenges we encountered during Advaita's development in~\appref{sec:challenges}.

Using the eBPF subsystem, Advaita provides a programmable instrumentation framework within the Linux kernel, allowing custom logic to execute safely in response to kernel and userspace events. 
Utilizing kprobes and uprobes, eBPF can trace cryptographic operations in both the Android kernel and app-specific native libraries (\textbf{CR1:}~$\ratehigh$) without application modifications (\textbf{CR2:}~$\ratehigh$).
\ eBPF programs are portable across devices due to the stable Linux kernel ABI and GKI~\cite{GenericKernelImage}, and are not restricted by device-specific system modules (\vantagefig{6}) (\textbf{CR3:}~$\ratehigh$). 
The eBPF verifier ensures program safety through static analysis, preventing loops and unbounded memory accesses (\textbf{CR4:}~$\ratehigh$). Instrumentation occurs at the kernel level and attaches only to specific cryptographic functions, making it difficult for apps to detect (\textbf{CR5:}~$\ratehigh$). 
Finally, eBPF probes attach system-wide, tracing all processes that invoke a given function without per-app configuration (\textbf{CR6:}~$\ratehigh$).
Previous approaches that use eBPF include NCScope~\cite{zhou2022ncscope}, BPFroid~\cite{bpfroid}, and BPFDex~\cite{liBPFDexEnablingRobust2025}, which focus on malware detection and app unpacking rather than TLS instrumentation, while X-Ray-TLS~\cite{xraytls2024x} and Marvin~\cite{pourali2024racing} perform TLS instrumentation but do not perform actual TLS interception using eBPF\@. 
In particular, X-Ray-TLS offers TLS instrumentation but is not designed for Android and uses eBPF kprobes (\vantagefig{15}) only to detect TLS sessions, not to capture TLS keys. Further, they instead take process memory snapshots and extract TLS keys from these snapshots before and after the TLS key exchanges. Similarly,~\citeauthor{pourali2024racing} use eBPF for traffic separation and redirection, but capture traffic using Mitmproxy.

\section{Measurement Study}\label{sec:methods}
This section reports on a measurement study that we conducted using Advaita and
three other popular TLS instrumentation approaches, selected based on their
prevalence in prior work (Table~\ref{tab:comparison}). These approaches are as follows:
performing MITM using Mitmproxy, userspace library injection using Frida, and
source code instrumentation using Aosp-Sci. In the case of Frida, we perform
certificate pinning bypass using Objection and traffic capture using Mitmproxy.
We tested Advaita and three comparison techniques (Frida, Mitm, and Aosp-Sci) on 50 apps selected through greedy set-cover optimization over SDK and domain mappings derived from dynamic analysis of a large corpus of apps by an industry partner~\cite{appcensus}, ensuring maximal coverage of distinct data recipients and TLS library configurations. These apps include
\begin{enumerate*}[label= (\roman*), itemjoin={{, }}, itemjoin*={{, and }}]
\item popular apps with over a million downloads known to evade scrutiny under existing approaches, such as TikTok~\cite{TikTokAppsGoogle}
\item SDK-rich apps that communicate with many non-overlapping hosts and exhibit diverse behaviour
\item apps that use custom cross-platform frameworks such as Xamarin and Flutter.
\end{enumerate*} We list the apps tested in \appref{sec:applist}.

\paragraph{Experimentation:}\label{subsec:experimentation}
We performed manual testing on these 50 apps between January and April 2026 on a Google Pixel 6 running Android 15 (BUILD\@: BP1A.250305.019)~\cite{GooglePixelUpdate}, with each test lasting 20 minutes across the four approaches. While performing the app test, we collected a list of device-specific identifiers, including PIIs and other identifiers, which we use to identify PII in payloads captured during the analysis step. Among other artifacts, we collect a packet capture (PCAP) file for Advaita and Aosp-Sci tests to identify the hostnames using SNI and DNS records. Consequently, we use ALPN to identify the stream type, and the payload is decoded based on the selected HTTP protocol. In the case of Frida and Mitmproxy, we used the Magisk plugin Cert-Fixer~\cite{pavithranPwnlogsCertfixer2026} to install the Root CA, eBPF probes for traffic attribution, and collect Mitmproxy's intercepted flows in Wireguard Mode as traffic capture. 
We further collected Logcat~\cite{LogcatCommandlineTool} and Mitmproxy logs to identify certificate pinning failures. When an app implements certificate pinning and detects an MITM proxy, it may terminate the connection, abruptly reset it, or send an explicit TLS Alert (Certificate Unknown) error. Mitmproxy logs these failures in the connection summary, and corresponding exceptions sometimes appear in the Logcat buffer~\cite{ViewLogsLogcat}, indicating that the presented certificate did not match the pinned certificate. 

\paragraph{Data Recipients}
We classify destination hosts by the parent organization that operates the domain, grouping hosts under a single entity regardless of whether traffic originates from an embedded SDK or a direct API call. For example, \texttt{graph.facebook.com} and \texttt{b-graph.facebook.com} are both attributed to Meta. We refer to these entities as data recipients (DRs). We derive this mapping by extracting top-level domains from HTTP requests and PII transmissions and matching them against a proprietary database provided by an industry partner~\cite{appcensus}. This organization-level classification allows us to examine entities that may behave differently across instrumentation approaches, without focusing too much on high-volume endpoints.

\paragraph{Statistical Analysis}
We evaluate instrumentation techniques using two metrics: \emph{breadth coverage}, the number of HTTP requests each approach discovers, measuring how much TLS traffic it can decrypt; and \emph{depth coverage}, the number of PII types transmitted, measuring the sensitivity of the decrypted content. We restrict our scope to the PII types shown in Table~\ref{tab:pii_taxonomy}.
We perform statistical tests across instrumentation techniques for both datasets. We use Cochran's Q test~\cite{CochransTest2025} to detect differences in binary DR detection rates and the Friedman $\chi_{F}^2$ test~\cite{FriedmanTest2025} to compare median PII and HTTP transmission counts. Post-hoc pairwise comparisons use McNemar and Nemenyi tests with Bonferroni correction~\cite{BonferroniCorrection2025}. We further examine whether the instrumentation gap is consistent across HTTP protocol versions (1.1, 2, and 3) and PII type categories (Table~\ref{tab:pii_taxonomy}). For each category value, we apply Cochran's Q test to determine whether the four techniques differ in their detection rates (\textit{within-category analysis}). We then apply a $\chi^2$ test~\cite{ChisquaredTest2025} of independence per technique to determine whether its detection rate varies across category values (\textit{between-category analysis}).  
A technique whose detection is independent of both HTTP protocol version and PII type provides uniform coverage. 
In contrast, one whose detection depends on either dimension is structurally blind to certain protocols or data types. 
Finally, although we captured background app transmissions during each test run, we exclude them from our evaluation to isolate traffic attributable to direct user interaction.

\section{Evaluation of TLS Instrumentation Techniques}

In this section, we compare four TLS instrumentation techniques by examining the HTTP streams and PII types observed by each. Advaita decrypted 91\% of TLS sessions on average,\footnote{Advaita decrypted 37,007 out of 39,562 TLS sessions observed in the PCAP files} with detection rates independent of both protocol version and PII type. In \secref{subsec:gaps}, we show that unobserved traffic results from the interplay of multiple factors rather than a single cause such as certificate pinning, and that binary metrics alone provide an incomplete picture that may distort downstream privacy analysis.

\begin{figure*}[!tbp]
    \centering
    \includegraphics[width=\textwidth]{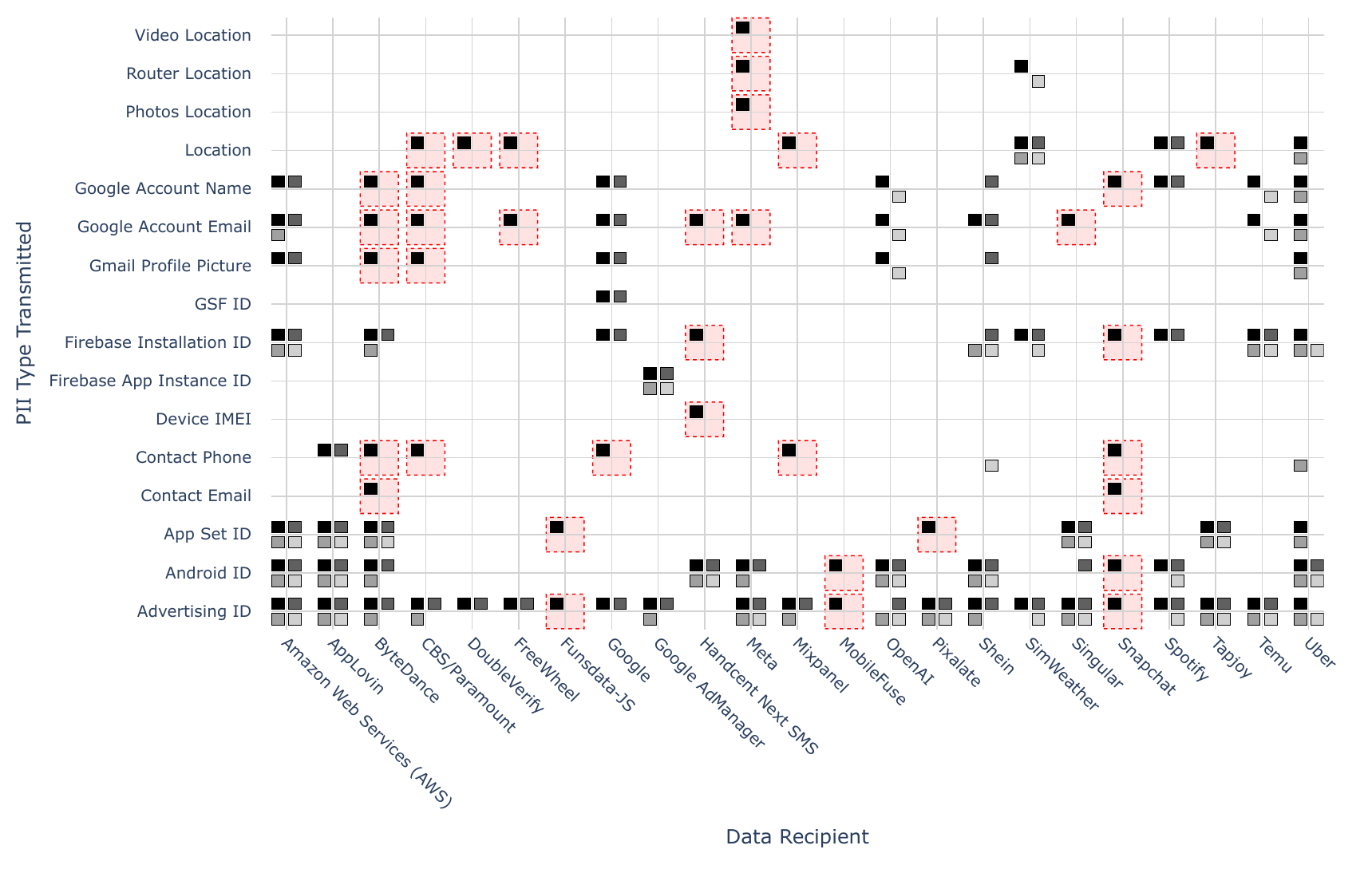}
    \caption{PII Ex-filtration by selected data recipients across TLS Instrumentation Techniques}{
    \parbox{\linewidth}{\small
Each cell quadrant represents ax technique showcasing PII detections by~\legendsquare{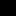}~Advaita,~\legendsquare{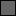}~Mitm,~\legendsquare{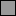}~Frida, and~\legendsquare{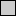}~Aosp-Sci, in clockwise order. We use~\legenddottedrect~to denote detections exclusive to Advaita.
We selected the top 25 DRs that transmit the most unique PII types and that miss significant PII transmissions across all four techniques. Overall, Advaita detected 16 PII types, with 31,047 transmissions from 151 unique DRs, observing 67.0\% more transmissions than the next-best technique, Mitm (18,594 transmissions, 122 DRs). Among the 185 unique DRs transmitting PII, 34 were exclusive to Advaita, including Snapchat, Meta, and ByteDance, which transmit using non-system, custom TLS libraries.
        }
    }\label{fig:pii}
    \Description{Figure shows PII Ex-filtration by top 25 DRs that transmit the most unique PII types. PII captures only by Advaita is highlighted. Full description in text/caption.}
\end{figure*}

\subsection{Evaluation based on HTTP requests observed}\label{sec:http}

We collected 165,813 HTTP requests across 2,098 unique hosts and three protocol versions (HTTP/1.1, 2, and 3) using four TLS instrumentation techniques. From these hosts, we identified 460 unique data recipients. Advaita detected 384 (83.5\%), followed by Mitm at 284 (61.7\%), Frida at 249 (54.1\%), and Aosp-Sci at 209 (45.4\%). Further, Advaita exclusively detected 109 data recipients, more than all the other instrumentation techniques combined (Mitm: 37, Frida: 15, Aosp-Sci: 14), while all four instrumentation techniques detected 161 DRs (35\%). Table~\ref{tab:sdk-detection} summarizes detection counts, coverage, and mean ranks from the Cochran's Q and Friedman tests. The Cochran's Q test confirms a statistically significant difference in detection capability across instrumentation techniques ($Q(3) = 209.88$, $p < 10^{-44}$). 
Post-hoc pairwise McNemar tests with Bonferroni-adjusted ($p$) show all pairwise differences are significant ($p < 0.01$), with Advaita outperforming the other three techniques (Table~\ref{tab:mcnemar}).
A complementary Friedman test on request counts confirms that traffic volume per data recipient also differs significantly across instrumentation techniques ($\chi_{F}^2 = 254.55$, $p < 10^{-54}$).

We further stratify detection rates by HTTP protocol version (Table~\ref{tab:protocol-detection}). Within each version, Cochran's Q confirms significant differences with $Q(3) = 79.6$, $p < 10^{-16}$ for HTTP/1.1; $Q(3) = 231.8$, $p < 10^{-49}$ for HTTP/2; and $Q(3) = 71.1$, $p < 10^{-14}$ for HTTP/3. A $\chi^2$ test of independence reveals that Advaita's detection rate is independent of protocol version ($\chi^2 = 1.785$; $p = 0.410$), remaining consistent at 81.2\%, 85.2\%, and 82.7\% for HTTP/1.1, 2, and 3, respectively. In contrast, all three other techniques exhibit significant detection dependence on protocol version ($p < 0.001$) with Mitm degrading from 63.8\% to 53.5\% to 32.0\%, Frida from 57.9\% to 40.9\% to 21.3\%, and Aosp-Sci from 54.6\% to 33.3\% to 29.3\%.
Advaita is therefore the only instrumentation technique whose detection capability is independent of the underlying HTTP protocol version (1.1, 2, or 3). 
In comparison, existing approaches systematically fail to capture data transmissions over modern HTTP protocol implementations such as HTTP/2 or HTTP/3.

\begin{table}[t]
    \centering
    \caption{Overall data recipient detection across instrumentation techniques with mean ranks derived from Cochran's Q ($Q$, binary detection) and Friedman ($F$, HTTP request counts) tests}
    \begin{tabularx}{\columnwidth}{@{}l *{4}{>{\centering\arraybackslash}X}@{}}
        \toprule
        \textbf{Vantage}\newline~\textbf{Type} & \textbf{Detected} \newline \textbf{DRs} & \textbf{Coverage (\%)} & \textbf{Mean Rank ($Q$)} & \textbf{Mean Rank ($F$)} \\
        \midrule
        \textbf{Advaita}  & 384/460 & 83.5 & 2.95 & 3.22 \\
        \textbf{Mitm}     & 284/460 & 61.7 & 2.51 & 2.42 \\
        \textbf{Frida}    & 249/460 & 54.1 & 2.36 & 2.25 \\
        \textbf{Aosp-Sci} & 209/460 & 45.4 & 2.18 & 2.11 \\
        \bottomrule
    \end{tabularx}\label{tab:sdk-detection}
\end{table}

\begin{table}[t]
    \caption{Pairwise McNemar test results for data recipient detection (with $p$-values)\textsuperscript{a}.}\label{tab:mcnemar}
    \begin{tabularx}{\columnwidth}{@{}l *{4}{>{\centering\arraybackslash}X}@{}}
        \toprule
        & \textbf{Advaita} & \textbf{Mitm} & \textbf{Frida} & \textbf{Aosp-Sci} \\
        \midrule
        \textbf{Advaita}   & --- & 147/47$^\dagger$ & 160/25$^\dagger$ & 191/16$^\dagger$ \\
        \textbf{Mitm}      &     & ---              & 72/37$^\dagger$  & 114/39$^\dagger$ \\
        \textbf{Frida}     &     &                  & ---              & 77/37$^\dagger$  \\
        \textbf{Aosp-Sci}  &     &                  &                  & ---              \\
        \bottomrule
    \end{tabularx}
    \par\vspace{2pt}
    \footnotesize\textsuperscript{a}Each cell shows row detects\,/\,column detects (discordant data recipient counts). For example, the Advaita--Mitm cell (147/47) indicates that Advaita detected 147 data recipients that Mitm missed, while Mitm detected 47 that Advaita missed. $^\dagger$All pairwise comparisons are significant after Bonferroni correction (adjusted $p<0.01$).
\end{table}

\begin{table}[t]
    \caption{Protocol-stratified data recipient detection rates (\%) across instrumentation techniques\textsuperscript{b}.}\label{tab:protocol-detection}
    \begin{tabularx}{\columnwidth}{@{}l *{5}{>{\centering\arraybackslash}X}@{}}
        \toprule
        & \textbf{Advaita} & \textbf{Mitm} & \textbf{Frida} & \textbf{\mbox{Aosp-Sci}} & \textbf{$Q$} \\
        \midrule
        \textbf{HTTP/1.1} & 81.2\% & 63.8\% & 57.9\% & 54.6\% & $79.6^\dagger$  \\
        \textbf{HTTP/2}   & 85.2\% & 53.5\% & 40.9\% & 33.3\% & $231.8^\dagger$ \\
        \textbf{HTTP/3}   & 82.7\% & 32.0\% & 21.3\% & 29.3\% & $71.1^\dagger$  \\
        \midrule
        \textbf{$\chi^2$ $p$} & 0.410 & {$<$0.001} & {$<$0.001} & {$<$0.001} & \\
        \bottomrule
    \end{tabularx}
    \par\vspace{2pt}
    \footnotesize\textsuperscript{b}Rows: Cochran's $Q$ tests whether instrumentation techniques differ within each protocol with $^\dagger p<0.001$. 
    Columns: $\chi^2$ tests whether detection varies across protocols within each vantage point. Advaita is protocol-independent ($p = 0.410$)
\end{table}

\subsection{Evaluation based on PIIs observed}\label{sec:pii}
\begin{table}[t]
    \caption{PII-category-stratified data recipient detection rates (\%) across instrumentation techniques\textsuperscript{c}.}\label{tab:pii-detection}
    \begin{tabularx}{\columnwidth}{@{}l *{5}{>{\centering\arraybackslash}X}@{}}
        \toprule
        & \textbf{Advaita} & \textbf{Mitm} & \textbf{Frida} & \textbf{\mbox{Aosp-Sci}} & \textbf{$Q$} \\
        \midrule
        \textbf{Account}      & 88.1\% & 29.9\% & 20.9\% & 17.9\% & $80.3^\dagger$  \\
        \textbf{Device}        & 80.8\% & 68.0\% & 67.0\% & 46.3\% & $70.9^\dagger$  \\
        \textbf{Installation}  & 83.8\% & 78.4\% & 73.0\% & 66.2\% & $8.8^\ddagger$  \\
        \textbf{Location}      & 88.9\% & 29.6\% & 22.2\% & 14.8\% & $35.0^\dagger$  \\
        \midrule
        \textbf{$\chi^2$ $p$} & 0.452 & {$<$0.001} & {$<$0.001} & {$<$0.001} & \\
        \bottomrule
    \end{tabularx}
    \par\vspace{2pt}
    \footnotesize\textsuperscript{c}Rows: Cochran's $Q$ tests whether techniques differ within each PII category with $^\dagger p<0.001$, $^\ddagger p<0.05$. 
    Columns: $\chi^2$ tests whether detection varies across PII categories within each vantage point. Advaita shows no significant effect ($p = 0.452$).
\end{table}

From the dataset of 50 apps we tested, we identified 77,242 observations of 16 PII distinct types transmitted (shown in Table~\ref{tab:pii_taxonomy}) to 185 data recipients across the four instrumentation techniques. 
We present a visual comparison of selected DRs in Figure~\ref{fig:pii}.
Upon performing Cochran's Q test for DR binary detection, we find a
statistically significant difference across the four instrumentation techniques
($Q$ = 65.06, $p < 10^{-13}$). A complementary Friedman test ($\chi_{F}^2$ =
112.19, $p < 10^{-23}$) on (DR, PII type) transmission counts, accounting for
PII transmission volumes, confirms this finding. With mean detection ranks of
Advaita (2.83), Mitm (2.52), Frida (2.51), Aosp-Sci (2.14) from the Cochran's Q
test, and mean transmission count ranks of Advaita (3.03), Mitm (2.43), Frida
(2.34), Aosp-Sci (2.20) from the Friedman test, we find that not only does
Advaita have a better detection rate for PII transmissions by DRs, but also
records more instances by traffic volume with statistically significantly better
median PII transmission count per DR and PII type capture, followed by Mitm,
Frida, and Aosp-Sci in that order. Post-hoc pairwise McNemar tests with
Bonferroni correction further confirm that all pairwise differences are
statistically significant (all $p \leq 0.006$) except for Frida and Mitm, which
do not differ (22 vs.~23, adjusted $p = 1.0$), with Advaita detecting 54 PII-transmitting data recipients missed by Frida (while Frida detects only 24 missed by Advaita), 47 PII-transmitting data recipients missed by Mitm (while Mitm detects only 18 missed by Advaita), and 71 PII-transmitting data recipients missed by Aosp-Sci (while Aosp-Sci detects only 7 missed by Advaita). 
Post-hoc Nemenyi test show that while Advaita statistically significantly outperforms all other tools, the differences among Mitm, Frida, and Aosp-Sci are not statistically significant.

We further perform between-category and within-category analysis for PII types by classifying the individual PII types into four categories:
Device Identifiers, Installation Identifiers, Account Identifiers, and Location-based Identifiers, as shown in Table~\ref{tab:pii_taxonomy}. Table~\ref{tab:pii-detection} presents the PII-category-stratified detection rates. Within each category, Cochran's $Q$ tests reveal statistically significant differences across instrumentation techniques, with Advaita achieving the highest detection rate in all four categories (80.8\%--88.9\%). The gap is most pronounced for Account ($Q(3) = 80.3$, $p < 10^{-16}$) and Location ($Q(3) = 35.0$, $p < 10^{-6}$), where the next best approach, Mitm, reaches only 29.9\% and 29.6\%, respectively. Between-category chi-squared tests reveal that Advaita ($p = 0.452$) detects PII independently of category, while Frida ($p < 0.001$), Mitm ($p < 0.001$), and Aosp-Sci ($p < 0.001$) exhibit category-dependent detection rates. These results confirm that the observability gap persists across all four PII categories, with Advaita maintaining higher detection rates regardless of the PII type being transmitted.

\begin{table*}[!t]
    \centering
    \small
    \caption{PII co-transmission with Advertising ID across TLS instrumentation techniques.\textsuperscript{a}}
    \setlength{\tabcolsep}{4pt}
    \begin{tabularx}{\textwidth}{@{}l ccccc c X@{}}
        \toprule
        \textbf{PII Type} & \textbf{Advaita} & \textbf{Frida} & \textbf{Mitm} & \textbf{Aosp-Sci} & \textbf{Advaita only} & \textbf{Total} & \textbf{Data Recipients detected only by Advaita} \\
 \midrule
        \multicolumn{8}{@{}l}{\textit{Linkage-restricted co-transmission}} \\[2pt]
        Android ID (SSAID) & 27 (25) & 25 (22) & 26 (21) & 16 (15) & 4 (3) & 33 (28) & Adobe, MobileFuse, Snapchat, The Trade Desk \\
        App Set ID & 29 (28) & 25 (24) & 25 (25) & 21 (20) & 2 (2) & 31 (30) & Funsdata-JS, Pixalate \\
        Firebase App Instance ID & 2 (0) & 2 (0) & 2 (0) & 2 (1) & 0 (0) & 3 (1) & --- \\
        Firebase Installation ID & 13 (6) & 12 (7) & 16 (8) & 10 (6) & 1 (0) & 18 (8) & Snapchat \\
        GSF ID & 2 (1) & 0 (0) & 2 (1) & 0 (0) & 0 (0) & 2 (1) & --- \\
        \midrule
        \multicolumn{8}{@{}l}{\textit{Policy-relevant co-transmission}} \\[2pt]
        Contact Email\rlap{$^{\dagger}$} & 2 (0) & 0 (0) & 0 (0) & 0 (0) & 2 (0) & 2 (0) & ByteDance, Snapchat \\
        Contact Phone\rlap{$^{\dagger}$} & 7 (2) & 2 (0) & 2 (1) & 1 (0) & 5 (1) & 8 (2) & ByteDance, CBS/Paramount, Google, Mixpanel, Snapchat \\
        Gmail Profile Picture\rlap{$^{\dagger}$} & 5 (1) & 1 (1) & 4 (0) & 1 (0) & 2 (0) & 8 (1) & ByteDance, CBS/Paramount \\
        Google Account Email\rlap{$^{\dagger}$} & 14 (5) & 4 (2) & 5 (1) & 2 (1) & 7 (3) & 17 (7) & Adobe, Amplitude, ByteDance, CBS/Paramount, FreeWheel, Meta, Singular \\
        Google Account Name & 11 (3) & 3 (2) & 6 (2) & 2 (1) & 3 (0) & 14 (5) & ByteDance, CBS/Paramount, Snapchat \\
        Location\rlap{$^{\dagger}$} & 11 (8) & 1 (1) & 5 (4) & 1 (0) & 6 (4) & 12 (9) & CBS/Paramount, DoubleVerify, FreeWheel, Mixpanel, Tapjoy, Verve \\
        Photos Location\rlap{$^{\dagger}$} & 1 (0) & 0 (0) & 0 (0) & 0 (0) & 1 (0) & 1 (0) & Meta \\
        Router Location\rlap{$^{\dagger}$} & 2 (1) & 0 (0) & 0 (0) & 1 (1) & 1 (0) & 2 (1) & Meta \\
        Video Location\rlap{$^{\dagger}$} & 1 (0) & 0 (0) & 0 (0) & 0 (0) & 1 (0) & 1 (0) & Meta \\
        \bottomrule
    \end{tabularx}
    \par\vspace{2pt}
    \raggedright
    \scriptsize\textsuperscript{a} Each cell shows the number of DRs transmitting this PII type (DRs co-transmitting with Advertising ID in the same request in parentheses). $^{\dagger}$~PII types where $\geq$40\% of detections were exclusive to Advaita.\label{tab:pii-cotransmission}
\end{table*}
\begin{figure}[!tbp]
    \centering
    \includegraphics[width=\linewidth]{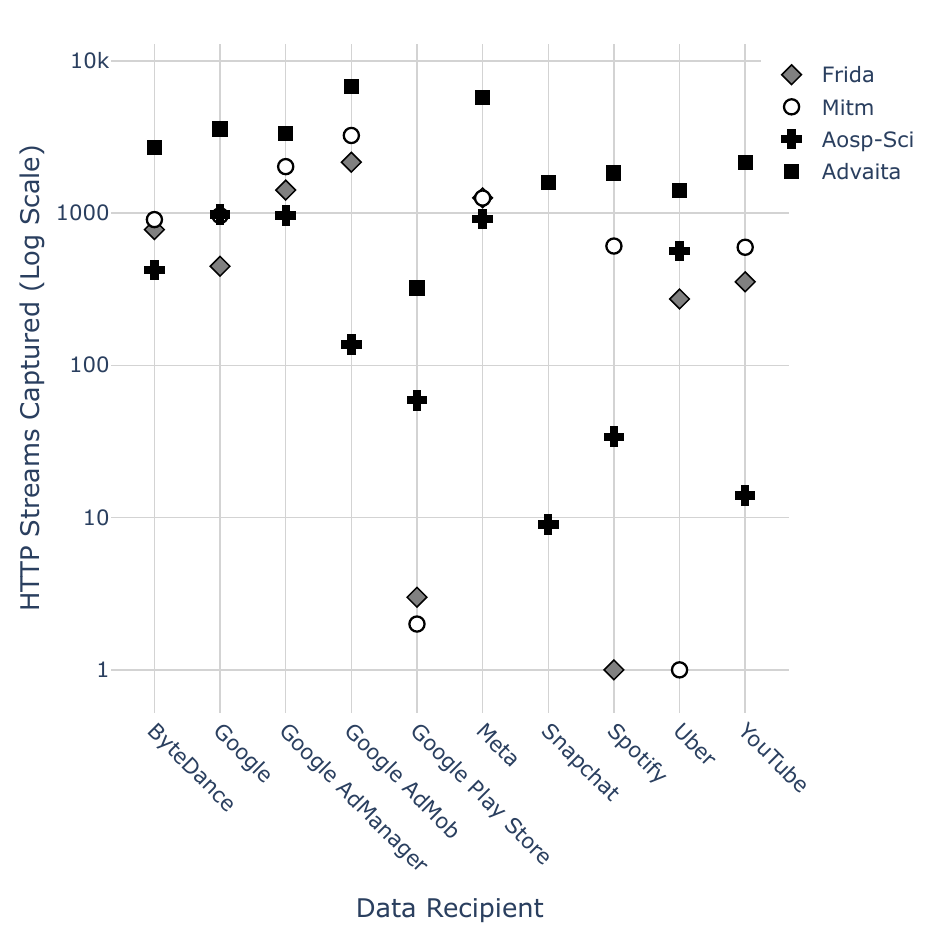}
    \caption{HTTP requests from selected Data Recipients}{
    \parbox{\linewidth}{\small
      With Advaita as reference, we try to quantify how much of DR's actual behaviour is observable using different techniques. To this end, we identified 10 data recipients, which 
      \begin{enumerate*}[label= (\roman*), itemjoin={{, }}, itemjoin*={{, and }}]
      \item use multiple TLS libraries
      \item are known to detect the TLS instrumentation
      \item miss significant traffic with PII transmissions.
      \end{enumerate*}
      When a DR detects that it is being instrumented, its behaviour may change. For example, Spotify detects Frida and sends 1 HTTP request, but reports 608 requests with Mitm. In contrast, certificate unpinning succeeds with Uber (273 requests), but Advaita still reports gaps in traffic coverage.
      }
    }\label{fig:pinning}
    \Description{Shows the affect of custom TLS libs/instrumentation detection on traffic capture. Full description provided in caption/text.}
\end{figure}

\subsection{Observability Gap Analysis}\label{subsec:gaps}

In \secref{sec:http} and \secref{sec:pii}, we demonstrated that Advaita significantly outperforms existing TLS instrumentation techniques in both breadth and depth of coverage, with results independent of HTTP protocol version or PII category. 
Using Advaita's data as a reference, we investigate the causes of gaps in the existing techniques.

Upon investigation, we find that existing tools miss a substantial portion of network activity. Among the 378 DRs observed by Advaita across 1,628 unique hosts, 215 (56.9\%) have at least one host missed by all three techniques, totalling 729 missed hosts that account for over 1~GB (22.89\%) of Advaita's total observed traffic by volume. The primary driver of these coverage gaps is the use of non-default TLS libraries rather than certificate pinning: of the 729 missed hosts, 587 (80.5\%) use non-default TLS libraries, while only 37 implement certificate pinning. This pattern is consistent at the DR level, where 192 of the 215 affected DRs (89.3\%) are missed through non-default TLS libraries, compared to just 23 (10.7\%) through System Conscrypt alone. Even among the 926 hosts that do use the System Conscrypt provider, 545 (58.9\%) were missed by at least one technique, suggesting that non-default TLS libraries compound the coverage limitations of existing tools.
Additionally, 139 DRs route traffic through multiple TLS libraries simultaneously. For these DRs, existing techniques capture only the subset of traffic flowing through the System Conscrypt provider, producing a distorted view of their data collection practices.
For example, ByteDance transmits over 550~MB across five TLS libraries, but Mitm captures traffic from only 41 of 109 hosts; the remaining 68 hosts account for over 200~MB, predominantly through TikTok's and CapCut's custom TLS libraries.

Consequently, we observed that even after using Frida and Objection to bypass pinning, the same hosts were still missed by Mitmproxy. We find additional evidence of pinning behaviour, depending on the TLS library, in Mitmproxy logs. Mitmproxy reported 64 unique DRs with pinning errors, of which only Meta and Google's \texttt{supl.google.com} reported custom TLS alerts for a \texttt{Bad Certificate} and an \texttt{Unknown CA}, respectively, which can be attributed to the use of custom TLS libraries. In contrast, all other DRs reported an error of \texttt{Certificate Unknown} when a pinning failure occurred. 

We further identified 10 DRs to understand these gaps, and show their HTTP request counts in Figure~\ref{fig:pinning}. 
While all except Spotify use custom TLS libraries, Google Play Store, Spotify, and Snapchat reported 3, 1, and 0 HTTP request captures for Frida, respectively, indicating that they detected Frida instrumentation and changed behaviour. In contrast, Uber reported 1 HTTP request for Mitm, 
while reporting 273 HTTP requests for Frida, highlighting that 
while certificate pinning did come into effect, it was neutralized with Frida certificate pinning bypass. For Google AdMob, Google AdManager, Meta, ByteDance, YouTube, and Snapchat, Mitmproxy reported certificate pinning failures, yet a non-trivial number of HTTP requests were still captured. We attribute this effect to the fact that certificate pinning is typically configured at the host or endpoint level rather than uniformly across all endpoints of a data recipient, so portions of a DR's traffic may still traverse unprotected paths. However, 65.2\% of all HTTP requests Advaita observed for the 10 selected DRs were still missed by other techniques, further illustrating that partial captures yield a fundamentally distorted view of data-collection behaviour.

We use this discussion to argue that unobserved traffic arises from the interplay of multiple factors rather than a single cause, and behavioural profiles constructed solely from certificate pinning detection~\cite{pradeep2022comparative} are incomplete. Partial observability does not offer a complete picture of a data recipient's behaviour, and conclusions drawn from such observations are unreliable. The consequential question, therefore, is not whether certificate pinning was detected or bypassed, but what fraction of a data recipient's behaviour was actually observed.

\section{Case Studies}
In this section, we present two case studies that illustrate the practical
consequences of TLS instrumentation coverage gaps.  In \S\ref{sec:violations},
we examine co-transmissions that may constitute violations of Google Play's
privacy policies, and in \S\ref{sec:background-transmissions}, we discuss
background transmissions observed by Advaita.

\subsection{Google Play Policy Violations}\label{sec:violations}
In Figure~\ref{fig:pii}, we observed several co-transmissions of the GAID
alongside persistent identifiers such as the GSF ID, Android ID, or App Set ID, to first-party and third-party destinations. In doing so, however, these data recipients undermine the primary privacy mechanism available to users for controlling ad-related tracking. When a user resets their GAID, the intent is to unlink past and future behavioural and ad-related data. However, transmission of a non-resettable identifier alongside a previously observed GAID allows the new GAID to be trivially re-linked to the existing profile, rendering the GAID reset ineffective.
For this reason, Google's Play Developer Program Policy explicitly prohibits
this practice. Despite this, our observations reveal PII transmissions alongside
GAID---which we call \emph{co-transmissions}---across our dataset, as shown in
Table~\ref{tab:pii-cotransmission}. Play's User Data and Ads
policies~\cite{UserDataPlay, AdsPlayConsole} restrict \emph{linking} the GAID to
these identifiers but does not explicitly forbid their co-transmission. Whether
a recipient links them is unobservable from the client; therefore, we report
co-transmission as a signal and observable proxy for potential server-side
linkages or missed opportunties to apply privacy-by-design principles such as
data separation and data minimization.

\paragraph{GAID Linkage-restricted Co-transmissions}
Among 15 PII types co-transmitted, 127 DR--PII pairs were observed by Advaita, compared to 93 (Mitm), 75 (Frida), and 57 (Aosp-Sci). Furthermore, 93 DR--PII pairs (61.2\%) were co-transmitted with the GAID in the same request, suggesting that the majority of observed co-transmissions are architecturally embedded rather than incidental. Advaita exclusively detected 35 DR--PII co-transmission pairs, among which 13 involved the same-request co-transmission, leaving existing approaches to miss a substantial share of all co-transmissions. Therefore, compliance audits conducted with other TLS instrumentation techniques may undercount prevalent policy violations.

\paragraph{GAID Policy-Relevant Co-transmissions}
Play Ads Policy limits \emph{linking} the GAID with all
personal and sensitive user data, including phonebook, contact, and device
location~\cite{AdsPlayConsole, UserDataPlay}, by requiring prominent
disclosure, user consent, and transparency. We observed 29 unique DRs
co-transmitting policy-relevant PII types with the GAID across all vantage
points; 26 were detected by Advaita and 12 were detected \emph{exclusively} by
Advaita. Whether these
transmissions satisfy disclosure and consent requirements cannot be determined
solely from traffic observation. However, the fact that existing tools cannot
detect them precludes even raising the question.

\paragraph{Persistent Device Identifier Transmissions}
Our data identified two apps co-transmitting a persistent identifier with the
GAID, a linkage-restricted pattern under the Play Ads Policy. YouTube
transmitted the GSF ID via its bundled Cronet variant, and Handcent NextSMS sent
the IMEI---an unresetable identifier---via Android System Conscrypt\footnote{We reported the IMEI transmission to Google; see \appref{app:handcent}.}.

\subsection{Background Transmissions}\label{sec:background-transmissions}
During our data analysis, we observed background transmissions
from commonly preinstalled apps such as Google Maps and Facebook
that were only visible in the Advaita case. Since we did not
deliberately test for this---in particular, the custom AOSP
build used by Aosp-Sci did not include these apps---we omit these results from the earlier section and include only transmissions triggered during deliberate testing. Nevertheless, some findings are notable, and we explore them further in this section.

Background traffic captured by Advaita reveals the transmission of 17 of the 19 PII
types to 57 unique DR--PII pairs, excluding only Video Location and Photos Location. Apps
transmitting GAID without user interaction include Facebook, Instagram, Shein,
 TikTok, Spotify, and Google Maps. Among the 11
  Google-associated apps identified, 10 perform background
 transmissions, all preinstalled and not removable by users. Google
 Services Framework (GSF) alone transmitted 16 distinct PII types
 through at least two TLS stacks (GMS Conscrypt and GMS Cronet) to
 at least five destination organizations, followed by Google Search
(8), Google Maps (7), Google Play Store and Gmail (6 each).
while five Google apps: GSF, Google Play Store, Pixel
Device Configuration Service, Gmail, and YouTube, transmitted GSF
ID using their own Cronet variants or GMS Conscrypt. GSF and Google
Play Store additionally transmitted Device Serial, and GSF
transmitted IMEI via GMS Cronet. These results underscore that
significant PII-carrying network traffic is generated without
direct user interaction while apps are not even visible to the user.

\section{Limitations, Future Work \& Recommendations}

\paragraph{Limitations} While our eBPF-based TLS instrumentation solution,
Advaita, already outperforms other techniques, it has several limitations.
First, Advaita requires flashing a custom kernel, which in turn requires an
unlocked device bootloader. Some device manufacturers, such as Samsung, have
disabled bootloader unlocking on consumer devices, restricting Advaita's
deployment. At the same time, results may vary across devices whose custom
Android builds introduce additional TLS libraries or modify Android system
behaviour. Second, our dataset comprises 50 apps, selected to span SDK-rich
and popularity tiers, but a larger corpus would strengthen generalizability.
Third, traffic generation when testing relies on manual app interaction,
which may not exercise all code paths that trigger PII transmissions. 
Fourth, Advaita currently relies on zygote injection to hook inlined functions
within application processes, as it does not yet support hooking into compressed
ELF objects embedded in APK files that are not extracted to disk, and therefore
may be detectable by some apps (\secref{subsec:injection}). Zygote injection can
be replaced with a pure eBPF-based approach that instruments compressed ELF,
   eliminating the need for process injection.  
   Finally, our host-to-company
   mapping depends on a third-party industry partner whose coverage---while
   comprehensive---may not capture all data recipients, potentially
   underestimating the true number of destination organizations.

\paragraph{Future Work} 
In addition to addressing the current limitations, our analysis uncovered
several directions for future investigation. First, we observed evidence of
cross-app tracking. For instance, we observed that a shared ByteDance device
identifier was transmitted by both CapCut and TikTok to ByteDance and Google
AdMob, and was detected only by Advaita. Additionally, all Meta apps in our
dataset shared account-associated identifiers across app boundaries. Second, we
observed policy-relevant transmission patterns subject to ID bridging. In
particular, we found that Instagram transmits the SSAID alongside Router
Location and, in separate requests, transmits the SSAID with photo and location
metadata to \texttt{graph.instagram.com} when a user posts a picture, while
simultaneously transmitting the GAID over the same QUIC connection. If these
identifiers are bridged on the server side, they might violate Google Play's
restrictions on linking persistent device identifiers with personal
data~\cite{UserDataPlay}. 
Third, building on the observability gaps identified in
\secref{subsec:gaps}, future work should investigate how SDK
behaviour may change in response to instrumentation detection and
whether such behavioural adaptation constitutes a deliberate evasion
strategy. For example, while Shein and Temu are frequently
scrutinized for aggressive data
collection~\cite{liuOneChinasMost2023, SHEINShoppingApp,
researchWeBelievePDD2023}, neither uses custom TLS
libraries, and their traffic does not differ significantly
across approaches. However, the Shein app contacts endpoints
associated with Tongdun, a Chinese device-fingerprinting
SDK, and transmissions to \texttt{us-behaviour.apitd.net}
were observed only under Frida and Mitm. As the payload was
encrypted independently of TLS, we hypothesize that the app
transmits additional PII (Figure~\ref{fig:pii}) when it
detects instrumentation tools.  
Fourth, an unlocked bootloader restricts Advaita to the
\texttt{BASIC\_INTEGRITY} level of the Play Integrity API\@. To gauge the
practical impact, we tested five banking apps outside our dataset (Chase, Bank
of America, TD Canada, Santander, and Axis Bank); none triggered root checks, and all launched and remained interactive without crashing on Advaita instrumentation. Analysis beyond the login screen requires real accounts and legal agreements with the bank, so apps that demand higher integrity levels are left for future work.
Finally, Advaita needs to be extended to support
\texttt{kTLS}~\cite{KernelTLSOffload} for applications that offload encryption
to the kernel and applied to additional use cases, such as auditing VPN clients
and end-to-end encrypted (E2EE) messengers like WhatsApp and Signal. The
Signal protocol's Double Ratchet also derives keys via HKDF and, because Advaita can
hook arbitrary user-space libraries, the same mechanism ought to be capable of
targeting this derivation, suggesting a path toward E2EE support.
Apps that eschew HKDF and roll their own key derivation would likely evade our
specific approach; however, its underlying ideas may still aid methods for
application-layer TLS\@.

\paragraph{Recommendations}
We recommend that Android and device manufacturers allow users to load eBPF programs on their own devices to enable independent transparency and auditing of network behaviour. Additionally, as discussed in \secref{sec:vantages}, BoringSSL serves as a common denominator across Android TLS implementations. If Google were to mandate that all BoringSSL builds include User Statically Defined Tracing (USDT) probes~\cite{USDTEBPFDocs} that enable TLS key logging, researchers and users could extract session keys without invasive instrumentation, perhaps through the developer options with a visible status-based indicator when it is operational.

\section{Conclusion}
This paper contributes to the understanding of encrypted mobile
application traffic and its privacy implications. We have shown
that sensitive information, including location data, device
identifiers, and usage patterns, is transmitted by apps and
SDKs via encrypted TLS channels to both first- and third-party
endpoints, yet TLS key logging on Android production devices
remains effectively unavailable to users. Due to architectural
constraints and TLS stack fragmentation, there exists a
fundamental asymmetry; apps can transmit data without any
opportunity for independent verification by users or
researchers. Through rigorous quantitative assessment and
statistical analysis, we established that our eBPF-based
solution, Advaita, provides significantly better TLS
instrumentation coverage than existing alternatives. We demonstrated the impact of these coverage gaps by showing that popular data recipients, including ByteDance and Meta, co-transmit PII in ways that may
violate Google Play's policies, transmissions that existing tools fail to observe entirely.

\begin{acks}
We thank the anonymous reviewers for their helpful comments. This work was supported in part by NSERC Discovery Grant RGPIN-2018-04237, National Cybersecurity Consortium Project 2025-1770, and a grant from AppCensus Canada. This project was made possible in part through the support of the National Cybersecurity Consortium and the Government of Canada (CSIN). Ce projet a \'et\'e rendu possible en partie gr\^ace au soutien du Consortium national pour la cybers\'ecurit\'e et du gouvernement du Canada (RIC).
\end{acks}

\bibliographystyle{ACM-Reference-Format}
\balance
\bibliography{paper}

\clearpage
\appendix

\section{Open Science}\label{sec:open-science}

\paragraph{Instrumentation Framework}
The Advaita instrumentation framework is proprietary, and cannot be released at this time. For potential research-related inquiries, please contact the authors.
We provide instead a detailed description of the system architecture, hooking mechanisms, and eBPF probe logic in \secref{sec:advaita} and \appref{sec:challenges}, sufficient for an independent reimplementation.

\paragraph{App Test Lists, Analysis Code \& Artifact Repository}\label{sec:applist}
We archive the list of tested apps, datasets, and analysis code on Zenodo~\cite{advaita-artifact} and maintain them at \url{https://github.com/xandfury/advaita_artifacts/}. We do not provide raw network captures due to the presence of sensitive user-generated content.

\paragraph{Host-to-Company Mapping}
The mapping from observed hostnames to parent organizations was 
provided by a third-party industry partner, AppCensus~\cite{appcensus}, under a data-sharing agreement that prohibits redistribution. 
Researchers seeking access to the raw mapping may contact the partner directly.

\section{Implementation Challenges}\label{sec:challenges}

In \secref{sec:advaita}, we discussed how our framework, Advaita, uses eBPF probes for TLS instrumentation by hooking into various vantage points (\secref{sec:vantages}). However, instrumenting these vantage points presents some practical challenges, some of which we discuss in this section. 

\paragraph{In-Kernel Dynamic Runtime Root}
Loading eBPF programs into the kernel is a privileged operation by design, requiring \texttt{CAP\_BPF} and \texttt{CAP\_PERFMON} capabilities, which Android's SELinux policy denies to userspace processes on production devices. To address this, we built a custom GKI kernel that grants these capabilities to our instrumentation process at runtime, scoping privilege to Advaita alone, eliminating the need for a rooted device. Since GKI kernels conform to a stable KMI and are thus portable, we can extend our instrumentation to other devices running a similar KMI-compatible kernel without requiring per-vendor adaptation.

\paragraph{BoringSSL Instrumentation}
At the BoringSSL layer, TLS keys can be collected via a callback
function~\cite{ConscryptCommonSrca}. System WebView removes or inlines this facility in production builds, and enabling it in System Conscrypt requires the injection techniques discussed in~\secref{subsec:injection}. Even with injection, key extraction is not straightforward, for two reasons rooted in BoringSSL's design. First, \texttt{BoringCrypto}, BoringSSL's core cryptographic module, is FIPS-140~\cite{computersecuritydivisionCryptographicModuleValidation2016}
compliant, and verifies integrity at initialization and continuously at runtime by comparing HMAC results against precomputed values. Hooking these functions inserts breakpoints by injecting trap instructions, causing HMAC validation failures and triggering tamper-detection alerts. Second, BoringSSL guarantees no API or Application Binary Interface (ABI)~\cite{GoogleBoringssl2025} stability, so users have no stable instrumentation tracepoints to hook. To circumvent these
integrity checks, Advaita adds a probe targeting the \texttt{check\_test}
function~\cite{BoringsslCryptoFipsmodule} alongside the probes above. It reads the expected HMAC value and uses eBPF to overwrite the calculated value with it, neutralizing the tamper-detection mechanism. To
account for ABI inconsistencies, Advaita performs static analysis on ELF libraries to find relevant functions for key extraction.

\section{Responsible Disclosure}

\paragraph{Response to Coordinated Disclosure}
We responsibly disclosed our findings to the relevant first parties in early
July 2026, allowing the customary 90-day window before publication. While Google
acknowledged our findings and confirmed that co-transmission \emph{is a signal}
that identifiers \emph{could} be used non-compliantly on the backend, they stated that
co-transmission alone is not sufficient evidence of policy violations.
Snapchat acknowledged our report, while Shopify and Uber engaged
constructively and asked for relevant transmission excerpts. ByteDance replied
that our report did not relate to the exercise of data-protection rights and did
not address its substance. Meta and the remaining companies had not responded at
the time of writing.

\paragraph{Device IMEI transmission by Handcent Next SMS}\label{app:handcent}

Our findings revealed that the Handcent Next SMS app, available on the Play Store, transmits at least 8 distinct PII types to 26 companies, including IMEI, Firebase Installation ID, and Google Account Email to its own first-party domains, contact phone numbers to AppLovin, and Firebase App Instance IDs and GAIDs to Google AdManager. 
We reported these findings to Google; while they did not classify this as a vulnerability, they indicated they may pass it to the feature team for remediation.

\section{Testing Methodology}

\paragraph{Manual Testing}
We tested all apps on a Pixel 6 running Android 15
(\secref{subsec:experimentation}) on four different phones, each factory reset
once before the study. We then recorded the devices' identifiers and account
details listed in Table~\ref{tab:pii_taxonomy}, which serve as the ground truth
for PII detection. Each app was installed from Google Play and exercised for 20
minutes (\secref{subsec:experimentation}), following a fixed script: launch,
accept permission and consent prompts, sign in with the test account where the
app required it, and navigate every top-level screen, triggering ads, location
features, and other functionality opportunistically. The GAID was not reset between
apps, so we observed the same value across all captures for each technique; this
allowed us to trace its propagation across recipients
in~\secref{sec:violations}.

\paragraph{Exclusion Of Selected Techniques}
We noted that while eBPF, MITM, userspace library injection (Frida), and
Aosp-Sci can be deployed on real Android devices, VMI works only on emulators.
Linux Kernel Modules often face restrictions due to safety and kernel signing
requirements. Furthermore, while a kernel module can theoretically extract TLS
keys from memory, we found no existing technique that instruments app TLS this
way and works on real Android devices. Meanwhile, application modification does
not provide system-wide monitoring, requiring each app to be modified
individually. Therefore, we select eBPF, MITM, Frida, and Aosp-Sci as our
candidates for comparison for TLS instrumentation, while excluding the rest.

\paragraph{Classification Scheme}
For the systematization discussed in~\secref{sec:related}, we use the Medium
category for nuances that do not fit squarely as High or Low extremals. Further, we assign ratings per technique and reflect the strongest capability reported across the cited works, with Medium denoting a property that holds under some deployments or configurations.

\end{document}